\documentclass[
  onecolumn,english,aps,pra,
  superscriptaddress,amsmath,amssymb,floatfix, longbibliography
]{revtex4-2}

\usepackage[utf8]{inputenc} 
\usepackage[T1]{fontenc}    
\usepackage{url}            
\usepackage{booktabs}       
\usepackage{amsfonts, amsmath, amssymb}       
\usepackage{nicefrac}       
\usepackage{microtype}      
\usepackage{amsthm}
\usepackage{amsfonts}
\usepackage{amsmath}
\usepackage{amssymb}
\usepackage{graphicx}
\usepackage{verbatim}
\usepackage[colorlinks]{hyperref}

\usepackage{braket}
\usepackage{xcolor}
\usepackage{amssymb} 
\usepackage{graphicx}
\usepackage{mathtools}
\usepackage{hyperref}
\usepackage{mathrsfs}
\usepackage{color}
\usepackage{quantikz}
\usepackage{physics}
\usepackage{amsmath, amsthm}
\usepackage{mathtools}
\usepackage{bm}
\usepackage{algorithmic}
\usepackage{textcomp}
\usepackage{xcolor}
\usepackage{tikz}
\usetikzlibrary{positioning,calc}
\usepackage{physics}
\newcommand{\id}{\mathbb{I}}

\newcommand{\pvx}{\mathrm{PV}}
\newcommand{\ma}{\mathrm{ma}}
\newtheorem{thm}{Theorem}
\DeclareMathOperator*{\argmax}{arg\,max}
\usepackage[english]{babel}
\renewcommand{\selectlanguage}[1]{}

\begin{document}

\title{Phantom-Vertex QAOA}

\author{Jose Falla}
\email[]{jfalla@udel.edu}
\affiliation{Department of Physics and Astronomy, University of Delaware}
\affiliation{Quantum \& Condensed Matter Physics, Los Alamos National Laboratory}
\affiliation{Center for Quantum Computing, Los Alamos National Laboratory}

\author{Elijah Pelofske}
\affiliation{Quantum \& Condensed Matter Physics, Los Alamos National Laboratory}
\affiliation{Center for Quantum Computing, Los Alamos National Laboratory}

\author{Reuben Tate}
\affiliation{Information Sciences, Los Alamos National Laboratory}
\affiliation{Center for Quantum Computing, Los Alamos National Laboratory}

\author{Ilya Safro}
\affiliation{Department of Computer and Information Sciences, University of Delaware}

\begin{abstract}
We introduce Phantom-Vertex QAOA (PV-QAOA), a QAOA variant that augments the phase separator with one auxiliary vertex and weighted couplings to an original problem instance while evaluating solutions using only the original objective. This separation preserves the optimization problem while expanding the state-preparation ansatz. At QAOA depth 1 for MaxCut, we derive a closed-form edge expectation and establish a constant approximation ratio separation on star graphs. After finding no empirical evidence of an improvement for general families of graphs from real, uniform phantom-edge weights, we optimize layer-independent, nonuniform phantom-edge weights in noiseless statevector simulations of 20 connected 12-node Erd\H{o}s--R\'enyi graphs. At depth 1, learned-weight PV-QAOA numerically attains an approximation ratio of 1 on all tested instances. Rather than a quantum advantage, we attribute these results to the effective encoding of optimal solutions in the learned couplings between the phantom vertex and the original graph vertices.
\end{abstract}

\maketitle

\section{Introduction}
\label{sec:introduction}
For a fixed number of alternating Hamiltonian-evolution layers in a quantum algorithm such as QAOA, how much can the best achievable approximation ratio improve if the Hamiltonian that generates the phase evolution is allowed to differ from the one that defines the objective? 
An optimization objective assigns a value to every possible output. Choosing the interactions that make high-value outputs likely is a separate algorithmic decision. The Quantum Approximate Optimization Algorithm (QAOA)~\cite{farhi_quantum_2014} ties these roles together. Each layer uses the objective Hamiltonian to imprint phases, then mixes configurations so that their amplitudes interfere. For MaxCut, the objective counts the edges crossing a partition, so the same graph specifies both the score and the phase interactions.

Consider a star with $r$ leaves. In one QAOA layer, the light cone of an edge observable includes the edges incident on either endpoint~\cite{farhi_quantum_2020}. Every edge of a star touches the center, so every edge can already ``see'' the entire graph. Yet for every $r\geq 4$, even the best choice of angles leaves exactly one quarter of the edges uncut in expectation. A maximum cut requires all leaves to lie opposite the center in the same measurement. Complete graph visibility alone does not give the circuit the ability to generate those correlations.

In this paper, we separate the two roles experimentally within a different ansatz. We propose the \emph{phantom-vertex QAOA} (PV-QAOA), in which one auxiliary qubit couples to every original vertex during phase separation. Only the original edges contribute to the measured cut. This construction builds on modified phase operators~\cite{wilkie_quantum_2024} and on phantom edges added between original vertices~\cite{langfitt_phantom_2025}. Here all added interactions share a single auxiliary endpoint. 
Similar techniques are also used in classical computing for acceleration or better approximation. Adding a single vertex adjacent to every original vertex raises the algebraic connectivity of an unweighted graph by one~\cite{merris1998laplacian} and gives classical message-passing algorithms a two-step route for exchanging information between distant vertices~\cite{southern2025understanding}. The same technique was also used to compute graph centralities on the original graph from effective resistances on the augmented graph. PV-QAOA applies this principle to quantum optimization by using the augmented graph to prepare correlations among the original qubits, while the original graph alone determines the cut value.

On every star with an even number of leaves, one layer of PV-QAOA produces a maximum cut with certainty. The coupling is uniform across all phantom edges, and both its strength and the two QAOA angles can be fixed before the number of leaves is known. A single choice of interactions and angles thus closes the approximation gap across an infinite family without fitting any member of it.

\noindent\textbf{Our contributions:}
\begin{itemize}
    \item We prove an exact parity-dependent separation. For even $r\geq 4$, the optimal one-layer approximation ratio rises from $3/4$ to $1$. For odd $r$, the additional term in each edge correlation cannot improve the cut, and the optimized uniform-coupling construction attains exactly the standard QAOA.
    \item For unweighted graphs, we derive one-layer edge expectation and reduce uniform coupling optimization to a one-dimensional search over the phase angle. At each angle, it suffices to compare optimized standard QAOA  with one explicit choice of mixer angle and accumulated phantom phase.
    \item On small connected Erd\H{o}s--R\'enyi graphs, noiseless simulations with individually learned couplings shared across layers reached the maximum expected cut to numerical precision, using fewer parameters than full multi-angle QAOA~\cite{herrman_multi-angle_2022}. This expressivity comes at a cost. Classical training can encode cut information in the couplings, and a direct compilation must serialize two-qubit gates that share the auxiliary qubit, increasing physical depth at fixed QAOA layer count.
\end{itemize}

\section{Background}
\label{sec:background}
\subsection{Standard QAOA and MaxCut}

Let $G = (V, E)$ be an undirected, unweighted graph with $n = |V|$ vertices and edge set $E$. For a spin assignment $z \in \{-1, +1\}^{n}$, the MaxCut objective is
\begin{equation}
    \label{eq:maxcut_obj}
    C_{G}(z) = \sum_{(i, j) \in E}\frac{1}{2}(1 - z_{i}z_{j}).
\end{equation}
Replacing each classical spin by a Pauli-$Z$ operator yields the diagonal cost Hamiltonian
\begin{equation}
    \label{eq:maxcut_hamiltonian}
    H_{C}(G) = \sum_{(i, j) \in E}C_{ij}, \qquad C_{ij} = \frac{1}{2}(\id - Z_{i}Z_{j}).
\end{equation}
Every computational basis state is an eigenstate of $H_{C}$, with eigenvalue equal to its cut value.

Standard QAOA uses the transverse-field mixer Hamiltonian
\begin{equation}
    \label{eq:mixer_hamiltonian}
    H_{B} = \sum_{i \in V}X_{i}
\end{equation}
and the initial state $\ket{+}^{\otimes n}$. At depth $p$, the ansatz is
\begin{equation}
    \label{eq:standard_ansatz}
    \ket{\psi_{p}(\bm{\beta}, \bm{\gamma})} = \prod_{\ell = 1}^{p}e^{-i \beta_{\ell} H_{B}}e^{-i \gamma_{\ell} H_{C}(G)}\ket{+}^{\otimes n},
\end{equation}
where the product is a circuit ordered with layer $1$ acting first, and a total of $2p$ continuous parameters. The classical outer loop maximizes
\begin{equation}
    \label{eq:standard_obj}
    F_{p}(\bm{\beta}, \bm{\gamma}) = \bra{\psi_{p}}H_{C}(G)\ket{\psi_{p}}.
\end{equation}
For instances whose optimum $C_{\max}(G)$ is known, we report the approximation ratio
\begin{equation}
    \label{eq:approx_ratio}
    \text{AR}_{p} = \expval{C} / C_{\max}(G).
\end{equation}

\subsection{Phantom-Vertex Phase Hamiltonian}
\label{sec:pv-formalism}

We begin the phantom-vertex formulation by introducing an auxiliary vertex $a \notin V$ and a selected neighbor set $S \subseteq V$. We henceforth refer to the original graph with the additional phantom vertex and phantom edges as the \emph{lifted graph}. The lifted graph has vertex set $\widetilde V = V \cup \{a\}$ and phantom edges $E_{a} = \{(i, a): i \in S\}$. The original edges retain their weights, while the phantom edges receive real weights $\bm{\alpha}=(\alpha_i)_{i\in S}$. In this construction, the Hamiltonian used for phase separation is
\begin{equation}
    \label{eq:pv-hamiltonian}
    H_{\pvx}(G,S,\bm{\alpha}) = H_C(G)\otimes\id_{a} + \sum_{i\in S}\alpha_i C_{ia}.
\end{equation}
The auxiliary interactions in~\eqref{eq:pv-hamiltonian} are not part of the optimization objective. Measurement instead uses
\begin{equation}
    \label{eq:measurement-hamiltonian}
    H_{\mathrm{meas}}=H_C(G)\otimes\id_a.
\end{equation}
Phantom-vertex QAOA intentionally decouples the operator that shapes the variational state from the operator that scores the state, and the addition of the identity operator preserves the dimensionality match between the lifted graph Hamiltonian and the measurement Hamiltonian.

Using the $(n + 1)$-qubit mixer $\widetilde H_B=\sum_{i\in\widetilde V}X_i$, the phantom-vertex state is
\begin{equation}
   \label{eq:pv-state}
   \ket{\psi_{p}^{\pvx}} = \prod_{\ell=1}^{p}e^{-i\beta_\ell\widetilde H_B}e^{-i\gamma_\ell H_{\pvx}(G,S,\bm{\alpha})}\ket{+}^{\otimes (n + 1)},
\end{equation}
and the optimized objective is
\begin{equation}
    \label{eq:pv-objective}
    F_{p}^{\pvx} = \bra{\psi_p^{\pvx}}H_{\mathrm{meas}}\ket{\psi_p^{\pvx}}.
\end{equation}
When $\bm{\alpha}=\bm{0}$, the phantom qubit factorizes and $F_p^{\pvx}$ reduces exactly to standard QAOA on $G$. Standard QAOA is therefore embedded in the phantom-vertex family.

As for parametrization of the phantom-edge weights, we consider two constructions. In the \emph{shared-weight} construction, $\alpha_{i} = \alpha$ for every $i \in S$, adding only one scalar to the standard $2p$ QAOA angles. In the \emph{learned-weight} construction, every phantom edge has its own $\alpha_{i}$, shared across circuit layers, for a total of $2p + |S|$ parameters. In this work, we restrict to $S = V$, although it is possible to choose $S$ based on graph features such as node degrees, algebraic distance~\cite{chen_algebraic_2011}, or random connectivity, to name a few, producing potentially varying results. 

\begin{figure}[!ht]
    \centering
    \includegraphics[scale=0.5]{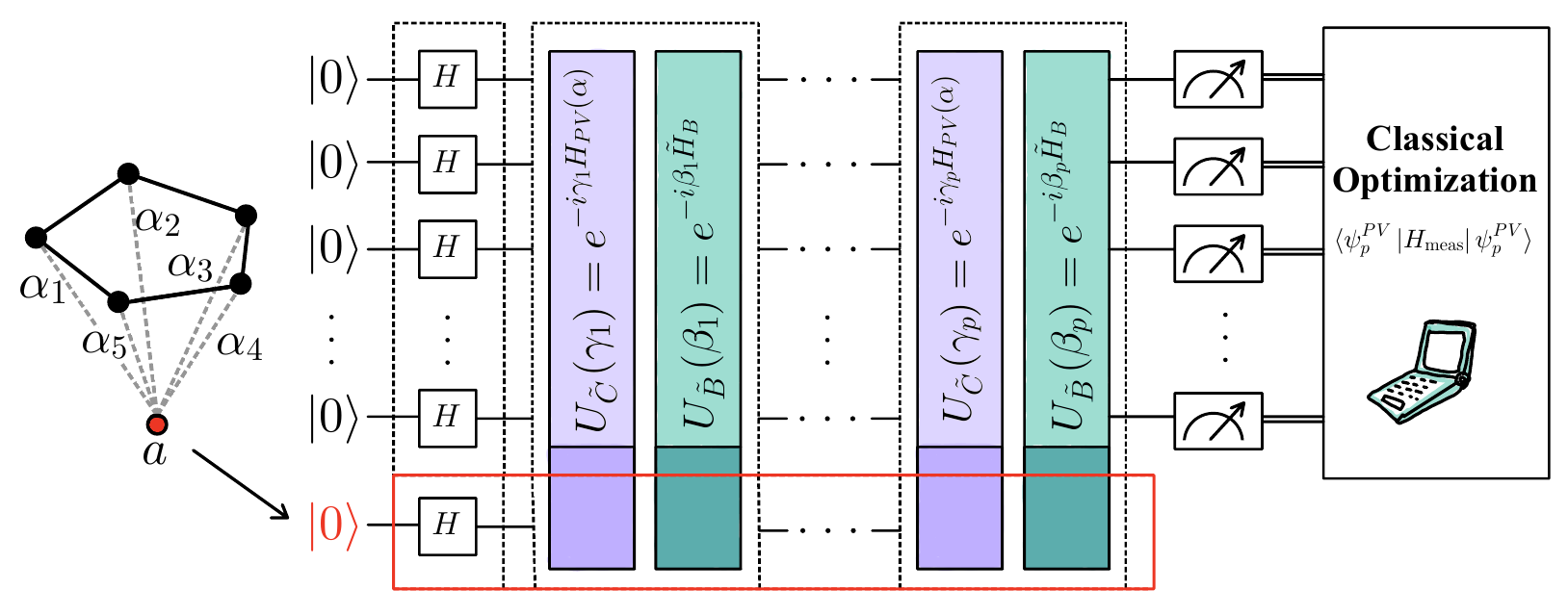}
    \caption{Schematic of Phantom-Vertex QAOA. The graph on the left shows how the standard QAOA ansatz is modified by the addition of a phantom vertex $a$ with phantom-edge weights $\bm{\alpha}$. The addition of the phantom vertex only modifies the phase Hamiltonian, while the objective is still measured only with respect to the original problem instance.}
    \label{fig:pv_qaoa_schematic}
\end{figure}

\subsection{Relation to Multi-Angle Parametrizations}

Multi-angle QAOA assigns independent angles to the individual mixer and cost terms~\cite{herrman_multi-angle_2022}. At layer $\ell$ its unitaries are
\begin{align}
    U_{B,\ell}^{\ma} &= \exp\!\left(-i\sum_{i\in V}\beta_{\ell,i}X_i\right), \\
    U_{C,\ell}^{\ma} &= \exp\!\left(-i\sum_{(i,j)\in E}\gamma_{\ell,ij}C_{ij}\right).
\end{align}
Full ma-QAOA therefore uses $p(|V| + |E|)$ parameters. In our comparison to ma-QAOA, we also restrict it to phase-only and mixer-only variants. In phase-only ma-QAOA, one $\beta_{\ell}$ is shared across vertices within each layer with independent $\gamma_{\ell,ij}$, for a total of $p(1 + |E|)$ parameters. On the other hand, mixer-only ma-QAOA has one $\gamma_{\ell}$ shared across each depth and independent $\beta_{\ell, i}$, for a total of $p(|V| + 1)$ parameters. Learned-weight phantom-vertex QAOA differs from this parameter construction as it retains shared QAOA angles within each layer, while a layer-independent vector $\bm{\alpha}$ changes the structure of the phase Hamiltonian itself.

\section{Related Work}
\label{sec:related-work}
Early analyses established a nontrivial behavior for QAOA on MaxCut and derived closed expressions at low depth~\cite{farhi_quantum_2014, wang2018fermionic}. Subsequent work studied parameter optimization, parameter transfer, and the mechanisms by which finite-depth QAOA can depart from adiabatic schedules~\cite{zhou2020performance}. The locality of fixed-depth QAOA has also been used to establish limitations. For one, on sufficiently large graphs, bounded-depth circuits only access bounded neighborhoods of each objective term~\cite{farhi_quantum_2020}. 

Several QAOA variants modify the ansatz by changing the number of learnable parameters, reducing the problem instance through symmetries~\cite{TBFS}, or changing the phase Hamiltonian~\cite{langfitt_phantom_2025, wilkie_quantum_2024}, to name a few. The quantum alternating operator framework typically uses problem-informed mixers and initial states to preserve feasible subspaces~\cite{hadfield2019alternating}. Warm-start constructions modify the initial state and mixer using classical relaxations~\cite{egger_warm-starting_2021}. Multi-angle QAOA assigns separate variational angles to individual terms and can improve shallow-depth approximation at the cost of a parameter count that grows with the instance~\cite{herrman_multi-angle_2022}. These approaches motivate our comparison with both full and restricted multi-angle parameterizations.

Most directly related are methods that alter the phase operator. Wilkie \emph{et al.} studied random, subgraph, triangle-removed, and degree-informed custom phase operators, demonstrating that state preparation can benefit from a Hamiltonian different from the measured objective~\cite{wilkie_quantum_2024}. Phantom-edge QAOA adds weighted nonedges to the phase graph while preserving the original measurement objective~\cite{langfitt_phantom_2025}. Phantom-vertex QAOA follows the same broad principle but introduces one auxiliary qubit and a star of tunable couplings, rather than completing or modifying edges solely among the original vertices. This changes both the circuit geometry and the parameterization: all added interactions share a common endpoint, and their weights may be learned with only $|S|$ additional parameters shared across depth, or only one additional parameter if the phantom-edge weights are uniform. 

\section{Results}
\label{sec:results}
\subsection{Depth-1 Expectation Value for Phantom-Vertex QAOA}
\label{sec:star-one}

We begin by calculating the analytical expectation value for depth-1 Phantom-Vertex QAOA by following the Pauli Solver algorithm~\cite{hadfield_quantum_2018}. The PV-QAOA state at depth $p = 1$ is given by (from Eq.~\ref{eq:pv-state})

\begin{equation}
    \label{eq:p1_pv_state}
    \ket{\psi_{1}^{\pvx}} = e^{-i\beta\widetilde H_B}e^{-i\gamma H_{\pvx}(G,S,\bm{\alpha})}\ket{+}^{\otimes (n + 1)},
\end{equation}
with $U_{H_{\pvx}} = e^{-i\gamma H_{\pvx}}$ and $U_{\tilde{B}}=e^{-i\beta H_{\tilde{B}}}$. For an original edge $(u, v)$,
\begin{equation*}
    \label{eq:one_edge_expectation}
    \expval{C_{uv}} = \frac{1}{2} - \frac{1}{2}\expval{Z_{u}Z_{v}}.
\end{equation*}
Now, we define $d_{u} = \text{deg}_{G}(u) - 1$, $d_{v} = \text{deg}_{G}(v) - 1$, and let $f = |N_{G}(u) \cap N_{G}(v)|$ be the number of triangles containing $(u, v)$. \\
For one qubit,
\begin{equation*}
    e^{i \beta X} Z e^{-i \beta X} = Z \cos{(2 \beta)} + Y \sin{(2 \beta)}.
\end{equation*}
With $c = \cos{(2 \beta)}$ and $s = \sin{(2 \beta)}$,
\begin{equation*}
\begin{split}
    U^{\dagger}_{\tilde{B}}Z_{u}Z_{v}U_{\tilde{B}} &= (cZ_{u} + sY_{u})(cZ_{v} + sY_{v}) \\
    &= c^{2}Z_{u}Z_{v} + cs(Y_{u}Z_{v} + Z_{u}Y_{v}) + s^{2}Y_{u}Y_{v}.
\end{split}
\end{equation*}
Therefore,
\begin{equation}
\label{eq:one_q_expectation}
    \expval{C_{uv}} = \frac{1}{2} - \frac{1}{2}\bigg{[}c^{2}\expval{Z_{u}Z_{v}}_{\gamma} + cs(\expval{Y_{u}Z_{v}}_{\gamma} + \expval{Z_{u}Y_{v}}_{\gamma}) + s^{2}\expval{Y_{u}Y_{v}}_{\gamma} \bigg{]},
\end{equation}
where $\expval{Q}_{\gamma} = \bra{+}U^{\dagger}_{H_{\pvx}} Q U_{H_{\pvx}} \ket{+}$. Because $Z_{u}Z_{v}$ commutes with every term in the diagonal phase Hamiltonian,
\begin{equation*}
    \expval{Z_{u}Z_{v}}_{\gamma} = \bra{+}Z_{u}Z_{v}\ket{+} = 0,
\end{equation*}
and the first term of Eq.~\ref{eq:one_q_expectation} vanishes. For the $Y_{u}Z_{v}$ contribution (ignoring global phases),
\begin{equation*}
    e^{-i \gamma Z_{u}Z_{v} / 2}Y_{u}Z_{v}e^{i \gamma Z_{u}Z_{v} / 2} = Y_{u}Z_{v}\cos{(\gamma)} - i Z_{u}Z_{v}Y_{u}Z_{v}\sin{(\gamma)}.
\end{equation*}
Since $Z_{u}Z_{v}Y_{u}Z_{v} = Z_{u}Y_{u} = -i X_{u}$, the sine term becomes,
\begin{equation*}
    -i(-iX_{u})\sin{(\gamma)} = -X_{u}\sin{(\gamma)},
\end{equation*}
and this is the only branch that contributes a non-zero expectation value. Each of the other $d_{u}$ original edges incident on $u$ contribute the cosine branch, so the contribution is $\cos^{d_{u}}{(\gamma)}$. Similarly, the phantom edge $(u, a)$ contributes $\cos{(\phi)}$, where $\phi = \alpha \gamma$. Therefore,
\begin{equation*}
    \expval{Y_{u}Z_{v}}_{\gamma} = -\sin{(\gamma)}\cos^{d_{u}}{(\gamma)}\cos{(\phi)},
\end{equation*}
and, by symmetry,
\begin{equation*}
    \expval{Z_{u}Y_{v}}_{\gamma} = -\sin{(\gamma)}\cos^{d_{v}}{(\gamma)}\cos{(\phi)}.
\end{equation*}
Therefore, these two terms contribute to Eq.~\ref{eq:one_q_expectation} as,
\begin{equation*}
\begin{split}
    -\frac{1}{2}cs(\expval{Y_{u}Z_{v}}_{\gamma} + \expval{Z_{u}Y_{v}}_{\gamma}) &=\frac{1}{2}cs\sin{(\gamma)}\cos{(\phi)}(\cos^{d_{u}}{(\gamma)} + \cos^{d_{v}}{(\gamma)}) \\
    &=\frac{\sin{(4\beta)}}{4}\sin{(\gamma)}\cos{(\phi)}(\cos^{d_{u}}{(\gamma)} + \cos^{d_{v}}{(\gamma)}).
\end{split}
\end{equation*}
Finally, the $Y_{u}Y_{v}$ contribution is where the triangle dependence of the graph enters. The operator $Z_{u}Z_{v}$ commutes with $Y_{u}Y_{v}$ since it anticommutes on two qubits. Therefore, the phase gate corresponding to $(u, v)$ has no effect. For non-common neighbors, suppose $w$ is adjacent to $u$ but not $v$. The sine branch of the $(u, w)$ phase gate leaves a $Z_{w}$ whose $\ket{+}$ expectation vanishes. For the cosine branch, there are $d_{u}-f$ such neighbors of $u$ and $d_{v} - f$ such neighbors of $v$. Together, these contributions give,
\begin{equation*}
    K = \cos^{d_{u} + d_{v} - 2f}{(\gamma)}.
\end{equation*}

As for the common neighbors, let $w$ be a common neighbor of $u$ and $v$. To eliminate $Z_{w}$, we must either select the cosine branch from both $(u, w)$ and $(v, w)$, or the sine branch from both. Selecting the two sine branches produces,
\begin{equation*}
    (-i)^{2}(Z_{u}Z_{w})(Z_{v}Z_{w})Y_{u}Y_{v}.
\end{equation*}
And since $(Z_{u}Z_{w})(Z_{v}Z_{w}) = Z_{u}Z_{v}$ and $Z_{u}Z_{v}Y_{u}Y_{v} = -X_{u}X_{v}$,
\begin{equation*}
    (-i)^{2}(-X_{u}X_{v}) = X_{u}X_{v}.
\end{equation*}
Thus, one paired-sine selection converts $Y_{u}Y_{v}$ into $X_{u}X_{v}$, whose $\ket{+}$ expectation is 1, whereas two paired-sine selections convert it back to a $Y$-type operator, giving an expectation value of zero. Therefore, an odd number of paired-sine selections must be made. For a common neighbor $w$, we define
\begin{equation*}
    a_{w} = \sin{(\theta_{uw})}\sin{(\theta_{vw})} \quad \text{and} \quad b_{w} = \cos{(\theta_{uw})}\cos{(\theta_{vw})},
\end{equation*}
where $\theta_{uw}$ and $\theta_{vw}$ are the phase angles of its two incident edges. The sum over all odd subsets $R$ of common neighbors is,
\begin{equation*}
    \sum_{R}\prod_{w \in R}a_{w}\prod_{w \notin R}b_{w}.
\end{equation*}
Using the odd-parity binomial identity,
\begin{equation*}
    \sum_{R}\prod_{w \in R}a_{w}\prod_{w \notin R}b_{w} = \frac{1}{2}\bigg{[}\prod_{w}(b_{w} + a_{w}) - \prod_{w}(b_{w} - a_{w})\bigg{]}.
\end{equation*}
Since $b_{w} + a_{w} = \cos{(\theta_{uw} - \theta_{vw}})$ and $b_{w} - a_{w} = \cos{(\theta_{uw} + \theta_{vw}})$,
\begin{equation}
\label{eq:yy_exp}
    \expval{Y_{u}Y_{v}}_{\gamma} = \frac{K}{2}\bigg{[}\prod_{w}\cos{(\theta_{uw} - \theta_{vw}}) - \prod_{w}\cos{(\theta_{uw} + \theta_{vw}})\bigg{]}.
\end{equation}
For each of the $f$ original common neighbors, $\theta_{uw} = \theta_{vw} = \gamma$, hence $\cos{(\theta_{uw} - \theta_{vw}}) = 1$, and $\cos{(\theta_{uw} + \theta_{vw}}) = \cos{(2\gamma)}$.

For the phantom common neighbor $a$, $\theta_{ua} = \theta_{va} = \phi$, and thus 
$\cos{(\theta_{ua} - \theta_{va}}) = 1$, $\cos{(\theta_{ua} + \theta_{va}}) = \cos{(2\phi)}$. Eq.~\ref{eq:yy_exp} then becomes,
\begin{equation*}
    \expval{Y_{u}Y_{v}}_{\gamma} = \frac{1}{2}\cos^{d_{u} + d_{v} - 2f}{(\gamma)}[1 - \cos^{f}{(2\gamma)}\cos{(2\phi)}],
\end{equation*}
and the contribution to the edge expectation is,
\begin{equation*}
    -\frac{1}{2}s^{2}\expval{Y_{u}Y_{v}}_{\gamma} = -\frac{\sin^{2}{(2\beta)}}{4}cos^{d_{u} + d_{v} - 2f}{(\gamma)}[1 - \cos^{f}{(2\gamma)}\cos{(2\phi)}].
\end{equation*}
Combining all contributions, Eq.~\ref{eq:one_q_expectation} becomes
\begin{equation}
\label{eq:exp_val_pv_p1}
\begin{split}
    \expval{C_{uv}} & = \frac{1}{2} + \frac{\sin{(4\beta)}}{4}\sin{(\gamma)}\cos{(\phi)}(\cos^{d_{u}}{(\gamma)} + \cos^{d_{v}}{(\gamma)}) \\
    &\quad - \frac{\sin^{2}{(2\beta)}}{4}\cos^{d_{u} + d_{v} - 2f}{(\gamma)}[1 - \cos^{f}{(2\gamma)}\cos{(2\phi)}].
\end{split}
\end{equation}

\subsection{Star Graphs}
\subsubsection{Standard QAOA on Star Graphs}
Let $K_{1, r}$ be a star graph with $r$ leaves around the central node. Noting that star graphs are triangle-free, we can obtain the expectation value for standard QAOA by setting $\phi=0$ in Eq.~\ref{eq:exp_val_pv_p1},
\begin{equation*}
    \expval{C_{uv}} = \frac{1}{2} + \frac{1}{4}\sin{(4 \beta)}\sin{(\gamma)}(1 + \cos^{r-1}{(\gamma)}).
\end{equation*}
Since all edges are equivalent,
\begin{equation*}
    F_{r}(\beta, \gamma) = \frac{r}{2} + \frac{r}{4}\sin{(4 \beta)}\sin{(\gamma)}(1 + \cos^{r-1}{(\gamma)}),
\end{equation*}
where $F_{r}(\beta, \gamma) = \expval{C_{K_{1,r}}}$. For a fixed $\gamma$, we can choose $\beta$ such that $\sin{(4 \beta)} = \text{sgn}[\sin{(\gamma)(1 + \cos^{r - 1}{(\gamma)})}]$. Therefore,
\begin{equation*}
    \max_{\beta} F_{r}(\beta, \gamma) = \frac{r}{2} + \frac{r}{4}\big|\sin{(\gamma)}(1 + \cos^{r-1}{(\gamma)})\big|.
\end{equation*}
One choice of maximizing $\beta$ is $\beta^{*} = \pi / 8$. The remaining maximization then becomes,
\begin{equation*}
    M_{k} = \max_{0 \leq \cos{(\gamma)} \leq 1} \sqrt{1 - \cos^{2}{(\gamma)}}\big(1 + \cos^{k}{(\gamma)}\big),
\end{equation*}
where $k = r-1$. This gives,
\begin{equation*}
    F^{*}_{r} = \frac{r}{2} + \frac{r}{4}M_{r-1}.
\end{equation*}
For $r = 1$ (single edge graph), $k = 0$, and
\begin{equation*}
    M_{0} = \max_{\cos{(\gamma)}}2\sqrt{1 - \cos^{2}{(\gamma)}} = 2,
\end{equation*}
when $\cos{(\gamma)} = 0$ and $\gamma = \pi / 2$. This is a single edge, so standard QAOA solves it exactly: $F^{*}_{1} = 1$.

















\begin{thm}
    Let $K_{1,r}$ be a star graph with $r$ leaves around the central node. For all $r \geq 4$,
    \begin{equation*}
        M_{k} = \max_{0 \leq \cos{(\gamma)} \leq 1}\sqrt{1-\cos^{2}{(\gamma)}}\big(1 + \cos^{k}{(\gamma)}\big) = 1,
    \end{equation*}
    and the objective value and approximation ratio (AR) become
    \begin{equation*}
        F_{r}^{*} = \frac{3r}{4} \quad \rightarrow \quad \text{AR} = \frac{3}{4}.
    \end{equation*}
\end{thm}

\begin{proof}
    For $0 \leq x \leq 1$, with $x = \cos{(\gamma)}$, $x^{k} \leq x^{3}$. It suffices to prove that, $\sqrt{1 - x^{2}}\big(1 + x^{3}\big) \leq 1$. Let $s = \sqrt{1 - x^{2}}$. For $x > 0$,
    \begin{equation*}
        \frac{1}{s} - 1 = \frac{1 - s}{s} = \frac{x^{2}}{s(1 + s)}.
    \end{equation*}
    Therefore, $x^{3} \leq \frac{1}{s - 1}$ is equivalent to,
    \begin{equation*}
        xs(1 + s) \leq 1 \quad \rightarrow \quad s(1 + x^{3}) \leq 1,
    \end{equation*}
    and, $\sqrt{1 - x^{2}}\big(1 + x^{k}\big) \leq 1$,
    for every $k \geq 3$. Equality is obtained at $x = 0$, corresponding to $\gamma^{*} = \frac{\pi}{2}$. Hence, for every $r \geq 4$,
    \begin{equation}
    \label{eq:ar_star_standard_qaoa}
        F_{r}^{*} = \frac{3r}{4} \quad \rightarrow \quad \text{AR} = \frac{3}{4}.
    \end{equation}
\end{proof}

\subsubsection{Phantom-Vertex QAOA on Star Graphs}
\label{sec:pv_qaoa_star}
A star graph is triangle-free, so $f = 0$. Eq.~\ref{eq:exp_val_pv_p1} reduces to
\begin{equation*}
    \expval{C_{uv}} = \frac{1}{2} + \frac{\sin{(4\beta)}}{4}\sin{(\gamma)}\cos{(\alpha\gamma)}\big(\cos^{d_{u}}{(\gamma)} + \cos^{d_{v}}{(\gamma)}\big) - \frac{\sin^{2}{(2\beta)}}{4}\cos^{d_{u} + d_{v}}{(\gamma)}[1 - \cos{(2\alpha\gamma)}].
\end{equation*}
For $K_{1,r}$, every original edge joins the center to a leaf, so $d_{u} = r - 1$, and $d_{v} = 0$. Each edge then has expectation
\begin{equation}
\label{eq:exp_val_pv_star}
    \expval{C_{uv}} = \frac{1}{2} + \frac{\sin{(4\beta)}}{4}\sin{(\gamma)}\cos{(\alpha\gamma)}(1 + \cos^{r-1}{(\gamma)}) - \frac{\sin^{2}{(2\beta)}}{4}\cos^{r-1}{(\gamma)}[1 - \cos{(2\alpha\gamma)}].
\end{equation}
For values $\beta = \frac{\pi}{4}$, $\gamma = \pi$, and $\alpha = \frac{1}{2}$,
\begin{equation*}
    \sin{(4\beta)} = 0, \quad \sin^{2}{(2\beta)} = 1, \quad \cos{(2\gamma\alpha)} = -1.
\end{equation*}
And Eq.~\ref{eq:exp_val_pv_star} becomes $\expval{C_{uv}} = \frac{1}{2} - \frac{1}{2}(-1)^{(r-1)}$. Thus, when $r$ is even, $(r-1)$ is odd, so $\expval{C_{uv}} = 1$ for every edge, and
\begin{equation}
\label{eq:max_cut_star}
    \expval{C_{G}} = r = \text{MaxCut}(K_{1,r}).
\end{equation}

\begin{figure}[!ht]
    \centering
    \includegraphics[scale=0.12]{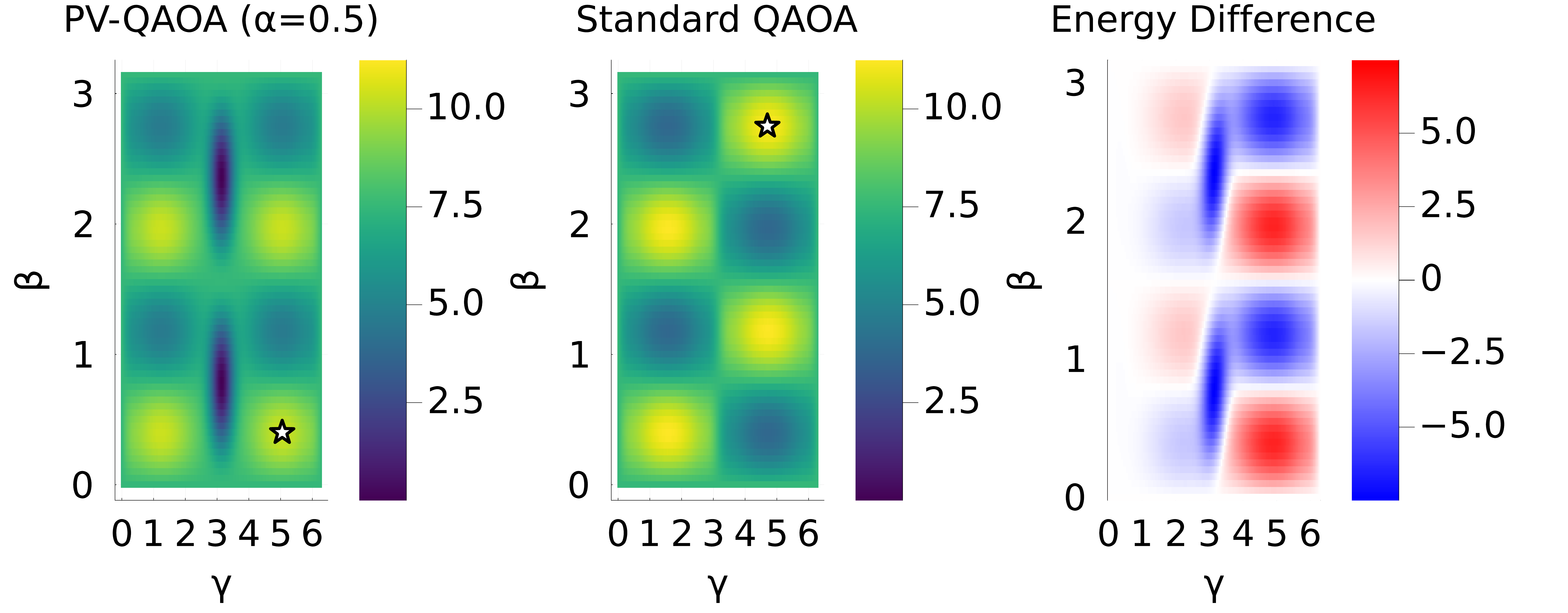}
    \caption{Energy landscapes (left and middle panels) for depth-1 Phantom-Vertex QAOA and standard QAOA on a 16-node star graph. The star icons on the heat maps mark $(\beta, \gamma)$ parameters that result in the maximum expectation value. The heat map on the right shows the energy difference between the two methods, with positive values (red) showing the regions where PV-QAOA performs better than standard QAOA.}
    \label{fig:star_landscape_odd}
\end{figure}

\begin{figure}[!ht]
    \centering
    \includegraphics[scale=0.12]{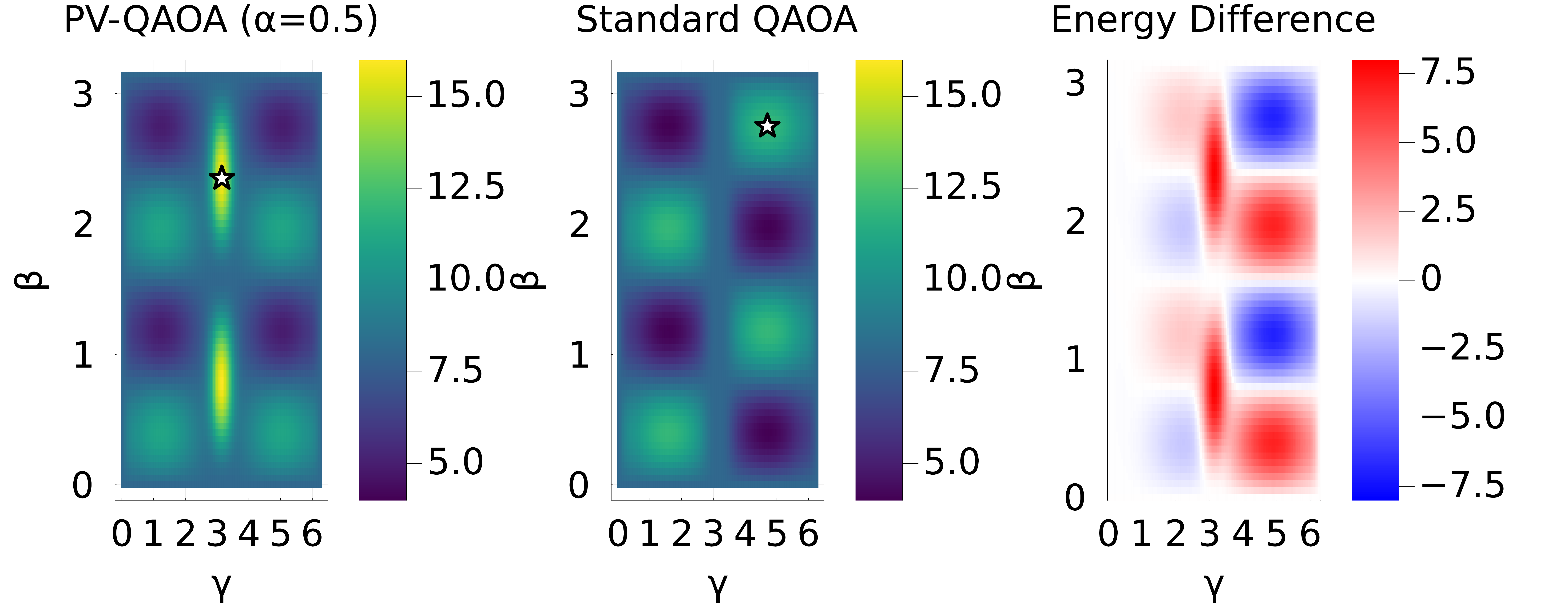}
    \caption{Energy landscapes (left and middle panels) for depth-1 Phantom-Vertex QAOA and standard QAOA on a 17-node star graph. The star icons on the heat maps mark the $(\beta, \gamma)$ parameters that result in the maximum expectation value. For PV-QAOA there is a parameter-space region where $\expval{C} = r = \text{MaxCut}(K_{1, 16})$. The heat map on the right shows the energy difference between the two methods, with positive values (red) showing the regions where PV-QAOA performs better than standard QAOA.}
    \label{fig:star_landscape_even}
\end{figure}

Fig.~\ref{fig:star_landscape_odd} and Fig.~\ref{fig:star_landscape_even} show two representative examples of depth-1 Phantom-Vertex QAOA on star graphs. Fig.~\ref{fig:star_landscape_odd} shows the energy landscape of a 16-node ($r = 15$) star graph. In this case, since $r$ is odd, PV-QAOA shows two bands where the (MaxCut) energy is zero, with no regions reaching the classical optimal solution $C_{\max} = 15$. Similarly, standard QAOA on the same graph shows regions where the energy reaches at most (Eq.~\ref{eq:ar_star_standard_qaoa}) $F^{*}_{15} = 11.25$. The rightmost panel shows the energy difference between PV-QAOA and standard QAOA. 

In contrast to this, Fig.~\ref{fig:star_landscape_even} shows a 17-node $(r = 16)$ star graph. Here, there are clear regions where PV-QAOA achieves the optimal (MaxCut) energy $C_{\max} = 16$, particularly when compared to standard QAOA, whose maximum energy is $F^{*}_{16} = 12$. As before, the rightmost panel on this figure shows the energy difference between PV-QAOA and standard QAOA. All heat maps were obtained through full statevector simulation using JuliQAOA~\cite{golden_juliqaoa_2023} on a discretized grid for $\beta \in \{0, \pi\}$ and $\gamma \in \{0, 2\pi\}$ with a 0.05 spacing between grid points.

\subsection{An optimum at $p=1$ can be chosen with $\phi=0$ or $\phi=\pi/2$}
\label{sec:optimal-weight}

Initial numerical studies (not presented in this work) show that, apart from the star graph family at QAOA depth 1, there is no empirical evidence that any real-valued, uniform phantom-edge weights (with $|S| = V$) result in a performance improvement over standard QAOA. Nevertheless, in this section we present a value of $\phi = \alpha\gamma$ (effectively an $\alpha$ value) that results in an optimum at depth-1 QAOA in general cases.

For most graphs, attempting to jointly optimize $\alpha, \gamma, \beta$ can be computationally expensive. We show that the only optimal values for $\alpha$ correspond to $\phi = 0$ (corresponding to standard QAOA) or $\phi = \frac{\pi}{2}$.

\begin{thm}
    \label{thm:two_optimal_phi}
    Let $G$ be an unweighted graph. Let $F(\gamma, \beta, \phi)$ be the depth-1 QAOA expectation on $G$ with parameters $\gamma,\beta,\phi$ defined as before. For all $\gamma \in \mathbb{R}$, we have
    \begin{equation*}
    \max_\phi \max_\beta F(\gamma,\beta,\phi) = \max \Big( \max_\beta F(\gamma,\beta, 0), F(\gamma, \pi/4,\pi/2)\Big).
    \end{equation*}
\end{thm}
\begin{proof}
First, we define the following:
    \begin{equation*}
            x = \sin(2\beta)\cos(\phi),~\quad y = \cos(2\beta),\quad~\text{and }\quad     z = \sin(2\beta)\sin(\phi).
    \end{equation*}
Note that the above is a transformation  from spherical coordinates (with inclination $2\beta$ and azimuth $\phi$) to cartesian coordinates in $x,y,z$ with radius 1. In particular, $x^2+y^2+z^2=1$, and moreover, every unit vector (in the $(x,y,z)$-coordinate system) has a corresponding $\beta$ and $\gamma$ that map to it. Let $\tilde{F}(x,y,z)$ be the expectation with parameters $x,y,z$. The above observations give that for all $\gamma > 0$,
    $$\max_\phi \max_\beta F(\gamma,\beta,\phi) = \max_{\substack{(x,y,z):\\ x^2+y^2+z^2 = 1}} \tilde{F}(x,y,z).$$
    For simplicity, we make some substitutions in the expectation formula for each edge $e = uv$:    
    \begin{align*}
    \ell_e(\gamma)
    &= \sin(\gamma)
    \left[\cos^{d_u}(\gamma)+\cos^{d_v}(\gamma)\right],\\
    p_e(\gamma)
    &= 
    \cos^{d_u+d_v-2f_{uv}}(\gamma),\\
    q_e(\gamma)
    &= 
    \cos^{d_u+d_v-2f_{uv}}(\gamma)
    \cos^{f_{uv}}(2\gamma).
    \end{align*}
    From Eq.~\ref{eq:exp_val_pv_p1}, this gives:
\begin{equation}
    \expval{C_{uv}} = \frac{1}{2} + \frac{\sin{(4\beta)}}{4}\cos{(\phi)}\ell_e(\gamma) - \frac{\sin^{2}{(2\beta)}}{4}p_e(\gamma) +  \frac{\sin^{2}{(2\beta)}}{4}\cos{(2\phi)q_e(\gamma)}.
\end{equation}
Using the double-angle identity on the $\sin(4\beta)$ factor:
$$\frac{\sin(4\beta)}{4}\cos(\phi) = \frac{2\sin(2\beta)\cos(2\beta)}{4}\cos(\phi) = \frac{xy}{2}.$$
Next, observe that $$\sin^2(2\beta) = \sin^2(2\beta)(\cos^2(\phi)+\sin^2(\phi)) = x^2+z^2.$$ Also, since $\cos(2\phi) = \cos^2(\phi) - \sin^2(\phi)$, we have
\begin{equation*}
        \sin^2(2\beta)\cos(2\phi) = \sin^2(2\beta)\cos^2(\phi) - \sin^2(2\beta)\sin^2(\phi) = x^2 - z^2.
\end{equation*}
Making all of the substitutions above, we get:
\begin{align*}
\langle C_{uv} \rangle & = \frac{1}{2} + \frac{xy}{2}\ell_e(\gamma) - \frac{x^2+z^2}{4}p_e(\gamma) + \frac{x^2-z^2}{4}q_e(\gamma) \\
& = \frac{1}{2} + \frac{\ell_e(\gamma)}{2}xy + \frac{q_e(\gamma) - p_e(\gamma)}{4} x^2 - \frac{p_e(\gamma) + q_e(\gamma)}{4} z^2
\end{align*}
Summing up the expectation over edges yields:
\begin{equation}
\label{eq:objective_pv}
\begin{split}
\tilde{F}(x,y,z) - \frac{|E|}{2} &= \frac{L}{2}xy - \frac{P-Q}{4} x^2 - \frac{P + Q}{4} z^2\\
&= axy + bx^2 +cz^2
\end{split}
\end{equation}
where,
$$L = \sum_{e \in E} \ell_e(\gamma), \quad P = \sum_{e \in E} p_e(\gamma), \quad Q = \sum_{e \in E} q_e(\gamma),$$
and,
$$a = \frac{L}{2}, \quad b = -\frac{P-Q}{4}, \quad c = -\frac{P+Q}{4}.$$
Letting $M = \begin{pmatrix} 
b & \frac{a}{2} & 0 \\
\frac{a}{2} & 0 & 0\\
0 & 0 & c
\end{pmatrix}$ and $\mathbf{x} = (x,y,z)^T$, we can rewrite Eq.~\ref{eq:objective_pv} as,
\begin{equation*}
    \tilde{F}(x,y,z) = \mathbf{x}^T M \mathbf{x} + \frac{|E|}{2}.
\end{equation*}
Note that the shift by $\frac{|E|}{2}$ does not change the argmax, so,
\begin{equation*}
        \argmax_{\phi,\beta} F(\gamma,\beta,\phi) = \argmax_{\substack{(x,y,z):\\ x^2+y^2+z^2 = 1}} \tilde{F}(x,y,z) = \argmax_{\substack{(x,y,z):\\ x^2+y^2+z^2 = 1}} \mathbf{x}^T M \mathbf{x}.
\end{equation*}
The right-hand side is equivalent to finding the optimizer of the Rayleigh quotient of $M$, which is known to have maximum value equal to the largest eigenvalue (with the maximizer being a corresponding eigenvector). Note that $M$ is a block-diagonal matrix (with a $2\times 2$ and a $1 \times 1$ block); the eigenvalues of $M$ are simply the eigenvalues of these blocks unioned together. Clearly, the eigenvalue $\lambda_z$ of the $1 \times 1$ block, $[c]$, is just $\lambda_z = c$ (with eigenvector being a vector in the $z$ direction). Let $M' = \begin{pmatrix} b & \frac{a}{2} \\ \frac{a}{2} & 0\end{pmatrix}$ be the $2 \times 2$ block of $M$; we first calculate $\det(M' - \lambda I)$:
$$\det(M'- \lambda I) = (b-\lambda)(-\lambda) - \frac{a^2}{4} = \lambda^2 - b\lambda -\frac{a^2}{4}.$$
Setting the above to zero and solving for $\lambda$ gives the eigenvalues:
$$\lambda_{\pm} = \frac{b\pm \sqrt{b^2+a^2}}{2},$$
with eigenvector lying entirely in the $xy$-plane. Note that clearly $\lambda_+ \geq \lambda_{-}$. So the largest eigenvalue is either $\lambda_z$ or $\lambda_+$. This gives,
\begin{equation*}
        \max_{\phi,\beta} F(\gamma,\beta,\phi) = \max_{\substack{(x,y,z):\\ x^2+y^2+z^2 = 1}} \tilde{F}(x,y,z) = \max_{\substack{(x,y,z):\\ x^2+y^2+z^2 = 1}} \mathbf{x}^T M \mathbf{x} = \frac{|E|}{2} + \max(\lambda_z, \lambda_+).
\end{equation*}
As previously mentioned, if $\max(\lambda_z, \lambda_+) = \lambda_z$, then the corresponding eigenvector (i.e. the optimizer) is in the $z = \sin(2\beta)\sin(\phi)$ direction, there is nothing in the $y = \cos(2\beta)$ direction, so $0 = \cos(2\beta) \implies \beta = \pi/4 \pmod{\pi/2}$. There is also nothing in the $x = \sin(2\beta)\cos(\phi)$ direction, so using $\beta = \pi/4$, we find that $0 = \sin(2\beta)\cos(\phi) = \cos(\phi)$, which implies $\phi = \pi/2 \pmod{\pi}$. This combined with the periodicity arguments in Section~\ref{sec:periodicity} mean that $\beta = \pi/4$ and $\phi = \pi/2$ are optimal in this case.

In the alternate case where $\max(\lambda_z, \lambda_+) = \lambda_+$, then the corresponding eigenvector (i.e. the optimizer) is in the $xy$-plane, with no component in the $z = \sin(2\beta)\sin(\phi)$ direction. For any choice of $\beta$ that makes $\sin(2\beta) = 0$, one can see that the expectation is $|E|/2$ independent of $\phi$ and hence $\phi = 0$ is (trivially) a maximizer. Otherwise, if $\sin(2\beta) \neq 0$, then it must be that $\sin(\phi) = 0$, implying that $\phi = 0 \pmod{\pi}$; combined with the periodicity arguments below, $\phi = 0$ is optimal in this case.
\end{proof}

\subsubsection{Periodicity}
\label{sec:periodicity}
One can show that $\beta$ is $\pi/2$ periodic. Also, one can show $F(\gamma, \beta, \phi + \pi) = F(\gamma, -\beta, \phi)$, so accounting for the ability to optimize for $\beta$, one has that $\phi$ is (effectively) $\pi$ periodic.


\subsection{Learning Phantom-Edge Weights}
\label{sec:learned-weight-results}

\begin{figure}[!ht]
    \centering
    \includegraphics[scale=0.2]{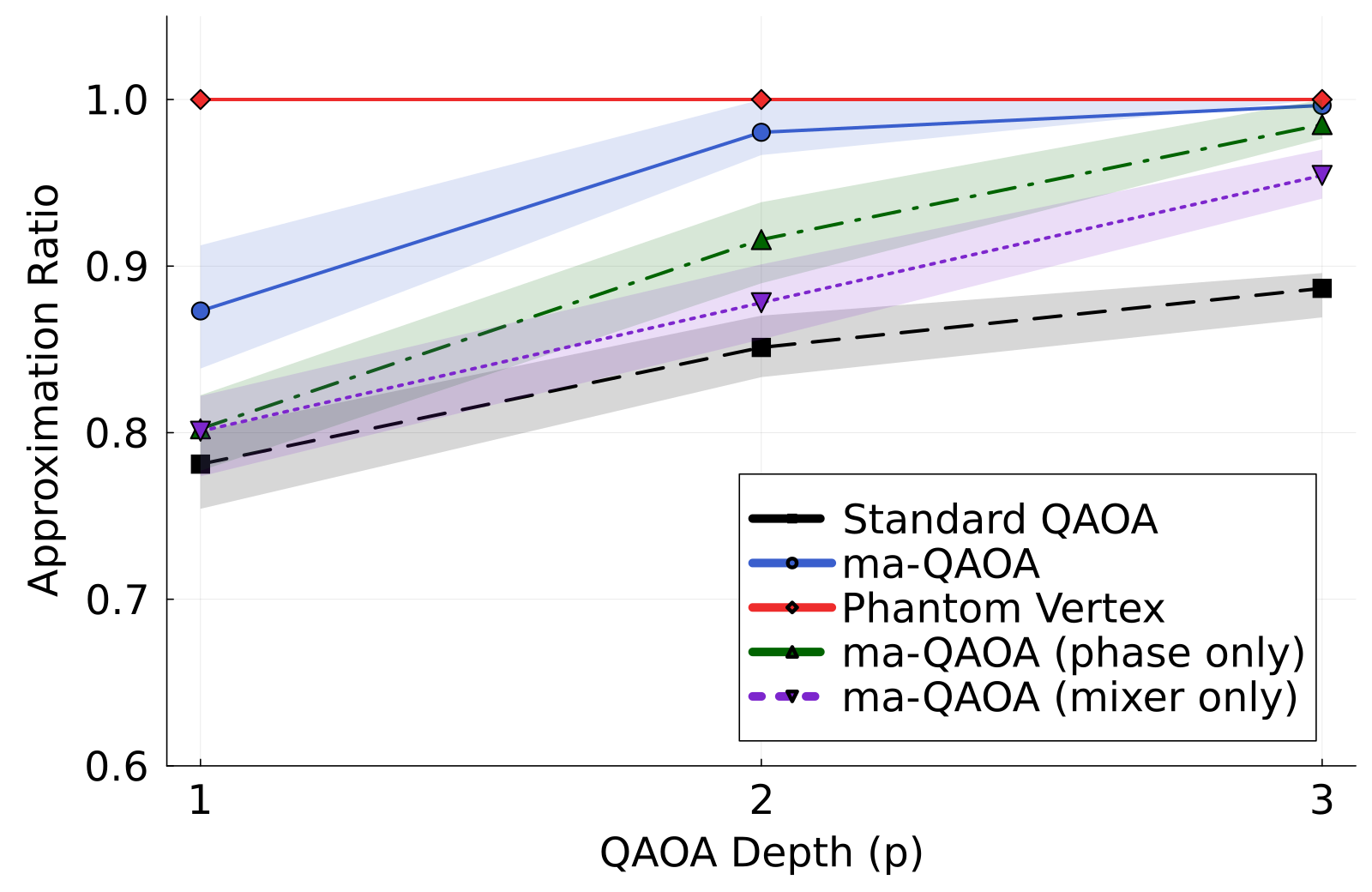}
    \caption{Comparison of Phantom-Vertex QAOA with learned phantom-edge weights $\bm{\alpha}$ with standard QAOA, multi-angle QAOA, and two ma-QAOA variants: phase-restricted ma-QAOA and mixer-restricted ma-QAOA. Curves represent the mean approximation ratio versus QAOA depth over 20 instances of 12-node connected Erd\H{o}s--R\'enyi graphs. The shaded regions represent the first and third quartiles.}
    \label{fig:five_methods_comparison}
\end{figure}

In this section, we focus on Phantom-Vertex QAOA beyond depth 1 by introducing the phantom-edge weights as learnable parameters. To retain a physical picture, regardless of QAOA depth, the phantom-edge weights are shared across layers, as opposed to ma-QAOA, where each layer receives its own set of variational parameters. This choice is two-fold: first, learned weights represent actual edge weights on the augmented graph and, second, the number of variational parameters is reduced compared to ma-QAOA. Fig.~\ref{fig:five_methods_comparison} shows the comparison between PV-QAOA and standard QAOA, along with ma-QAOA and two ma-QAOA variants.

\begin{table*}[t]
    \centering
    \caption{Learned phase and mixer angles for three instances (in Fig.~\ref{fig:five_methods_comparison}) of PV-QAOA at depth $p=1$. Each $\gamma$ lies within $9.2\times10^{-11}$ radians of an integer multiple of $\pi$ and each $\beta$ lies within $1.5\times10^{-10}$ radians of an odd multiple of $\pi/4$.}
    \label{tab:learned_params}
    \begin{tabular*}{\textwidth}{@{\extracolsep{\fill}}crcrc@{}}
        \toprule
        Instance & Learned $\gamma$ (rad) & Nearest $k\pi$
                 & Learned $\beta$ (rad) & Nearest odd multiple of $\pi/4$ \\
        \midrule
        1 & $-15.707963267974$ & $-5\pi$ & $-47.909287967259$ & $-61\pi/4$ \\
        2 & $3.141592653560$   & $\pi$   & $2.356194490223$   & $3\pi/4$ \\
        3 & $3.141592653607$   & $\pi$   & $0.785398163544$   & $\pi/4$ \\
        \bottomrule
    \end{tabular*}
\end{table*}

The implementation compares these five variational ansätze using noiseless, double-precision statevector simulation of unweighted MaxCut on connected Erd\H{o}s--R\'enyi graphs, using JuliQAOA~\cite{golden_juliqaoa_2023}. All graph instances are generated using Julia's Graph.jl library, where each graph $G_i \sim G(n, q)$, with $q = \bar{d} / (n-1)$, has $\bar{d}$ expected degree before conditioning on connectivity. All instances in our numerical studies have a value of $\bar{d} = 3.0$ and $n=12$. For all methods, every variational parameter is optimized over $\mathbb{R}$, meaning that the parameter search space is unbounded and there is no regularization, weight penalty, or explicit angle wrapping. Random initial coordinates are drawn from $\beta^{(0)} \sim \mathcal{U}(0, \pi)$ and $\gamma^{(0)} \sim \mathcal{U}(0, 2\pi)$, with random phantom initializations $\alpha_{v}^{(0)} \sim \mathcal{N}(0, 0.25^{2})$. The variational optimization is carried out using an L-BFGS unbounded optimizer with numerically estimated gradients over 10 random starts for each optimization instance. The approximation ratio (Eq.~\ref{eq:approx_ratio}) is reported as the mean over 20 graph instances, with the first and third quartiles shown as shaded regions in Fig.~\ref{fig:five_methods_comparison}. The salient feature from learned-weights PV-QAOA is that at depth one the approximation ratio saturates at a value of 1 for all 20 graph instances, which is due to the learned edge weights encoding the optimal solution into the ansatz. Table~\ref{tab:learned_params} shows the learned $\gamma$ and $\beta$ PV-QAOA parameters for the first three instances. Additionally, for the first instance, the vector of learned phantom-edge weights is $\bm{\alpha} = \{0.7, -1.3, 1.1, 1.5, 3.9, -1.3, 3.7, -0.9, -3.5, 1.3, 5.3, -0.9 \}$. For instance 1, $\gamma \approx -5\pi$ and $\alpha_{1} = 0.7$, giving $\phi_{1} \approx -7\pi/2 \equiv \pi/2 \pmod{2\pi}$. All values of $\phi$ fall in either $+\pi/2 \pmod{2\pi}$ or $-\pi/2 \pmod{2\pi}$. 

\section{Discussion}
\label{sec:discussion}
The analytical and numerical results indicate that PV-QAOA is best viewed as a structured engineering of the phase-separation ansatz that results in additional phase terms that provide, in some cases, effective phase cancellations. Because standard QAOA is recovered when the phantom weights vanish, the globally optimized phantom-vertex family, at shallow QAOA depths, cannot perform worse than standard QAOA in the ideal variational setting. Any claimed advantage consequently depends on optimizing the added weights together with the QAOA angles.

\subsection{Interpretation of the Star-Graph Separation}

The star-graph result provides an explicit example in which this landscape deformation yields a strict depth-one separation. For the star $K_{1,r}$, standard QAOA at $p=1$ has optimal expected cut value $F^{*}_{1}(K_{1,r}) = 3r / 4$ for $r \geq 4$.
In contrast, for even $r$, the all-vertex phantom construction with $\alpha=1/2$, $\gamma=\pi$, and $\beta=\pi/4$ cuts every original edge with probability one. Hence, for every even $r\geq4$, the approximation ratio increases from $3/4$ to $1$ at the same formal QAOA depth. This is not merely an optimizer-dependent numerical improvement: it follows from the exact depth-one expectation and supplies a family of instances with a constant approximation-ratio separation.

The same analysis also shows why the improvement should not be expected on all stars. When $r$ is odd, the relevant power $\cos^{r-1}(\gamma)$ is nonnegative. The contribution from both endpoints of an original edge coupling to the phantom vertex is then nonpositive, while the standard-QAOA contribution is attenuated by $|\cos(\alpha\gamma)|\leq1$. The shared all-vertex phantom construction therefore cannot improve the optimized depth-one value for odd $r$. The $n=16$ star sweep, for which $r=15$, is consistent with this prediction: no nonzero shared weight improves the $p=1$ ratio of $0.75$. 

\subsection{Parameter Learning in Phantom-Vertex QAOA}

Allowing the phantom-edge weights to be learned independently gives a more expressive but still structured ansatz. On the set of $n=12$ Erd\H{o}s--R\'enyi instances, learned-weight PV-QAOA reached an approximation ratio numerically equal to one at $p=1,2,$ and $3$. These examples suggest that layer-independent phantom weights can capture useful heterogeneity with substantially fewer parameters than assigning an independent angle to every mixer and cost term as in ma-QAOA~\cite{herrman_multi-angle_2022}.
These comparisons establish an average-case advantage for shallow depth QAOA. It should be noted that full unrestricted variational learning is hard and, for shallow QAOA depths, the presence of many local minima or vanishing gradients is not expected, making full variational learning more feasible. Furthermore, the learning of phantom-edge weights might be effectively encoding the solution, placing the cost of the optimization problem onto the classical optimizer rather than a quantum effect. As evidenced by the numerically-learned variational parameters (Table~\ref{tab:learned_params}), the classical optimizer is encoding the solution in the learned effective couplings between the phantom vertex and the original graph vertices, which after a single application of the effective mixer converts those encodings into optimal samples. It is worth noting that the optimal $\phi$ and $\beta$ values that are obtained from the learning procedure correspond to the same values seen in Theorem~\ref{thm:two_optimal_phi}, which suggest a possibility of extending this theorem to include graphs with nonuniform phantom-edge weights. Future study, on very large dense graph instances, is needed in order to quantify whether the learning even at depth one is making use of quantum entanglement effects in order to more efficiently arrive at optimal optimization problem solutions. 

\subsection{Resource Tradeoffs and Limitations}

The parameter efficiency of the phantom construction comes with an additional quantum computer implementation hardware cost compared to standard QAOA, for one layer. Shared-weight phantom-vertex QAOA adds one qubit and one scalar parameter, while the learned-weight version adds $|S|$ parameters shared across all layers. It also adds $|S|$ two-qubit phase interactions per QAOA layer. Because all of these interactions share the phantom qubit, they cannot be executed simultaneously using ordinary pairwise gates. Thus a circuit with formal QAOA depth $p$ can acquire an additional physical depth of order $p|S|$, before accounting for routing. 

The present numerical evidence is also limited to noiseless state-vector simulation of small graphs for which the exact MaxCut value can be computed. 
Moreover, the observed values depend on parameter bounds, initializations, restart counts, and local optimizer tolerances. Finally, the rigorous analysis currently applies to $p=1$ stars; it does not establish comparable guarantees for generic graphs or higher depth.

Several extensions follow naturally. 
First, the depth-one analysis could be generalized to identify degree-parity and common-neighbor conditions under which phantom couplings are beneficial. 
Second, the neighbor set $S$ could be selected using graph structure rather than fixed to all vertices, with the selection learned on training instances and tested for transfer. 
Third, layer-dependent weights and warm-started weight initializations offer additional expressivity, although each reduces the parameter and circuit-depth advantages of the present construction. 


\section{Conclusion}
\label{sec:conclusion}
We introduced PV-QAOA, a phase-Hamiltonian augmentation that adds one auxiliary vertex while preserving the original MaxCut objective. Our depth-1 analysis identifies a graph-dependent interference mechanism and establishes an exact separation on star graphs with an even number $r \geq 4$ of leaves. Additionally, numerical results on small connected Erd\H{o}s--R\'enyi graphs show that independently learned phantom-edge weights can attain the exact MaxCut expectation at shallow depth with fewer parameters than full multi-angle QAOA. PV-QAOA is an example of the broader principle behind modified phase operators in the QAOA algorithm~\cite{langfitt_phantom_2025,wilkie_quantum_2024}.
Numerical simulations suggest that, in the shared-weight construction, that PV-QAOA provides no increase in the approximation ratio (over standard QAOA) for most graphs. Theorem \ref{thm:two_optimal_phi} somewhat demystifies this observation, by showing that there are only two optimal values of $\phi = \alpha\gamma$, with $\phi = 0$ being one of them, corresponding to standard-QAOA. The star graphs with even $r$ demonstrate that the other optimal value of $\phi$, $\pi/2$, is indeed achievable. Characterizing the class of graphs for which $\phi = \pi/2$ is optimal is still an open question; we conjecture that this class is a vanishingly small fraction of all graphs.


\section*{Acknowledgments}
This research was supported by the U.S. Department of Energy through the Los Alamos National Laboratory (LANL), by the NNSA's Advanced Simulation and Computing Beyond Moore's Law Program at, and used resources provided by the Los Alamos National Laboratory Institutional Computing Program. Los Alamos National Laboratory is operated by Triad National Security, LLC, for the National Nuclear Security Administration of U.S. Department of Energy (Contract No. 89233218CNA000001). 
J.F. was supported by the U.S. Department of Energy (DOE) through a quantum computing program sponsored by the Los Alamos National Laboratory (LANL) Information Science \& Technology Institute for the 2026 Quantum Computing Summer School. LA-UR-26-30630.

\bibliographystyle{apsrev4-2}
\bibliography{references}

\end{document}